# Cyclic Storage Absorption Capacity Bounds for Feeder-Constrained BESS Sizing in EV Fast-Charging Stations

Tien-Khai Nguyen, Thi-Minh-Chau Le, Trong-Nghia Le, *Member, IEEE*, and Hoang-Minh-Vu Nguyen

***Abstract*— Battery energy storage systems (BESSs) can reduce electric vehicle (EV) fast-charging peaks, but conventional discharge-side sizing does not certify that the same feeder can restore the discharged energy before the next peak. This paper introduces cyclic storage absorption capacity (CSAC), the maximum energy that a radial feeder can restore to a BESS at a candidate bus over a prescribed recovery window while satisfying voltage, branch, transformer, and converter limits. Under lossless LinDistFlow assumptions, the hourly admissible charging interval is obtained in closed form over the full monitored bus set, yielding a background-feasibility gate and a duty-conditioned recovery certificate. On the IEEE 33-bus feeder, identical 0.5-MW hardware yields CSAC values from 3.800 to 2.660 MWh depending on electrical location. A 2.821-MWh station-driven duty is recoverable at charger-limited and transition buses but infeasible at a voltage-limited bus. Candidate-only monitoring is optimistic by up to 0.182 MWh. Against a 1,002-solve nonlinear AC benchmark, charger-limited cases agree within 0.26%, whereas voltage-limited screening is optimistic by 1.25–7.78% and therefore requires AC correction. On the IEEE 69-bus feeder, 20% background-load growth changes the problem from storage sizing to network remediation.**

Manuscript submitted: 30 September 2026

This work was supported by Ho Chi Minh City University of Technology and Engineering (HCM-UTE), Hanoi University of Science and Technology (HUST), and University of Architecture Ho Chi Minh City (UAH), Vietnam.

*(Corresponding author: Hoang-Minh-Vu Nguyen)*

Tien-Khai Nguyen and Trong-Nghia Le are with the Department of Electrical and Electronics Engineering, Ho Chi Minh City University of Technology and Engineering, 01 Vo Van Ngan, Thu Duc ward, Ho Chi Minh City 71307, Vietnam (e-mail: 2430605@student.hcmute.edu.vn; trongnghia@hcmute.edu.vn).

Thi-Minh-Chau Le is with the School of Electrical and Electronic Engineering, Hanoi University of Science and Technology, 01 Dai Co Viet, Bach Mai ward, Ha Noi 11618, Vietnam (e-mail: chau.lethiminh@hust.edu.vn).

Hoang-Minh-Vu Nguyen is with the Department of Urban Infrastructure Engineering, University of Architecture Ho Chi Minh City, 196 Pasteur, Xuan Hoa Ward, Ho Chi Minh City 72421, Vietnam (email: vu.nguyenhoangminh@uah.edu.vn).

## I. INTRODUCTION

THE continuing growth of high-power electric vehicle (EV) charging is shifting integration challenges from energy demand toward distribution-network capacity. Megawatt-class charging stations can impose large localized power excursions, while recent studies show that battery energy storage systems (BESSs) can reduce charging peaks and grid exposure [1]–[3].

Co-located BESSs therefore offer an alternative to immediate feeder reinforcement. Conventional sizing, however, is primarily discharge-oriented: the BESS is required to supply sufficient power and energy during the charging peak. Cyclic operation introduces a distinct requirement. After discharge, the BESS must recover that energy through the same feeder before the next duty cycle while the feeder continues to serve its background load. The planning question is therefore not only whether the BESS can support the peak, but whether the feeder can subsequently restore the discharged energy.

### *A. Literature Review and Research Gaps*

Grid-interactive fast-charging research has advanced BESS scheduling, coordinated station operation and network-aware planning. Real-time and predictive-control frameworks optimize storage operation under grid constraints [4], [5], while joint planning methods coordinate charging infrastructure with distribution-system decisions [6]. Grid-impact-aware electric-vehicle charging-station (EVCS) planning has further combined siting and allocation with nonlinear AC power-flow assessment [7]. These methods establish feasible schedules or infrastructure layouts, but feeder capability to restore a previously discharged BESS remains embedded in the optimized solution rather than exposed as an independent nodal quantity.

Related feeder-constrained BESS sizing has shown that post-stress recharge is distinct from branch-loading, voltage, converter, and energy adequacy; that study evaluates recharge through a minimum common-duration test under a prescribed allocation rather than a bus-specific recoverable-energy bound [8].

Hosting-capacity (HC) methods address a related problem by quantifying admissible EV demand under uncertainty and network constraints [9], while coordinated network assets can increase hosting capability and operating efficiency [10].

Their outputs, however, remain power or installation-capacity limits rather than the maximum energy recoverable after a specified BESS discharge over a finite window.

Aggregate-flexibility methods provide richer temporal representations. EV charging flexibility can be characterized with disaggregation guarantees [11], storage flexibility can preserve multi-period energy coupling [12] and network-constrained flexibility has been extended to active distribution systems and TSO–DSO coordination [13]–[15]. Recent methods also accommodate heterogeneous resources, nonconvex flexibility regions and system-wide flexibility boundaries [16]–[18]. These approaches capture temporal and network constraints, but their target object is a feasible trajectory set, aggregate region or interface capability rather than a bus-specific recoverable-energy bound tied to a prior discharge duty.

Feasibility itself is also layered. Device flexibility can be overstated when battery voltage dynamics are omitted [19], energy envelopes can depend on trajectory and state-dependent losses [20] and network voltage constraints can make flexibility regions nonconvex [21]. Hence device, trajectory and feeder feasibility are distinct. A cyclic-recovery certificate must therefore be explicitly conditioned on the feeder constraints governing recharge.

The unresolved planning gap is specific: existing formulations do not expose a nodal quantity that first requires an admissible background feeder state, then integrates feeder-feasible BESS charging power over a prescribed recovery window and finally compares the resulting recoverable energy with the discharged duty. If the discharged duty exceeds the recoverable-energy bound, $E_{\text{dis}} > E_i^{\text{rec}}$, increasing battery energy capacity alone cannot restore cyclic feasibility while the feeder, converter and recovery window remain unchanged. Conversely, if the background feeder is already infeasible before BESS charging, the problem is network remediation rather than storage sizing. A useful planning metric must distinguish these two mechanisms.

### *B. Contributions*

To close this gap, this paper introduces the cyclic storage absorption capacity (CSAC), $E_i^{\text{CSAC}}$ as the maximum energy that the existing feeder can deliver to BESS charging at candidate bus $i$ over a specified recovery window while satisfying the stated feeder and converter constraints. The contribution is not another BESS scheduling algorithm or another aggregate flexibility region. It is an analytically auditable capability certificate inserted before detailed storage scheduling.

1) A feeder-side cyclic recovery metric with an explicit admissibility domain. CSAC converts voltage, branch thermal, transformer and converter headrooms into a bus-specific recovery-energy quantity. A background-feasibility gate is evaluated first; gate failure leaves CSAC undefined and identifies a network-remediation problem rather than a zero-capacity site.

2) A full monitored-set closed-form bound for radial feeders. Under the stated lossless LinDistFlow assumptions, charging-induced voltage sensitivity is expressed through common-path resistance and the limiting voltage headroom is obtained over the complete monitored bus set. This yields exact per-hour feasible charging intervals within the screening model and proves that candidate-only monitoring is an upper-bound relaxation. In the IEEE 33-bus baseline, this relaxation affects 13 of 32 candidates and reaches 0.182 MWh at bus 12.

3) A duty-conditioned recovery certificate rather than a sizing heuristic. The comparison $E_{\text{dis}} \leq E_i^{\text{CSAC}}$ converts feeder capability into a cyclic feasibility test. If $E_{\text{dis}} > E_i^{\text{CSAC}}$ no feasible recovery profile exists under the stated screening model during the specified window. Monotonicity results then establish how the certificate changes with background loading, recovery duration and converter power. Numerically, the same hardware spans 3.800 to 2.660 MWh across the IEEE 33-bus feeder. The 2.821-MWh station-driven duty passes at buses 27 and 16 but fails at bus 18, while a 5.0-MWh duty exposes 31.6–88.0% overestimation by discharge-side sizing.

4) A quantified nonlinear fidelity boundary and cross-feeder test. A full-feeder AC bisection benchmark requires 1,002 nonlinear solves against zero for the closed-form screen. All 17 charger-limited candidates agree within 0.26%, whereas the 15 voltage-limited candidates exhibit 1.25–7.78% optimism, motivating an AC-correction trigger for the latter regime. On the IEEE 69-bus feeder, a 20% increase in background loading changes the planning domain from storage sizing to network remediation.

The remainder of this paper is organized as follows. Section II formulates CSAC and establishes the monitored-set headroom, recovery certificate and monotonicity results. Section III embeds the certificate in the BESS sizing workflow and constructs the station-driven duty. Section IV presents the IEEE 33-bus and IEEE 69-bus studies together with the nonlinear AC benchmark. Section V discusses the planning implications, limitations and conclusions.

## II. CYCLIC STORAGE ABSORPTION CAPACITY

### *A. Model and Assumptions*

Consider a radial feeder described by a tree $G = (\mathcal{N}, \mathcal{E})$ rooted at the substation bus 0, with non-root buses $\mathcal{N}^+ = \mathcal{N} \backslash \{0\}$, branch resistances and reactances $r_\ell, x_\ell$, branch ratings $S_\ell^{\text{max}}$, source-transformer rating $S_{\text{tr}}^{\text{max}}$, and substation voltage $V_0$. Let $P(i)$ denote the branch path from the root to bus $i$ and $v_{m,t}$ the squared voltage magnitude at bus $m$ and hour $t$; background (pre-BESS) quantities carry a superscript 0. The recovery window is $\Omega_{\text{rec}} = \{22:00, \ldots, 05:00\}$, representing eight 1-h intervals over 22:00–06:00, with $\Delta t = 1$ h. A BESS at candidate bus $i$ recharges with power $p_{i,t}^B \in [0, P^B]$ through a converter rated $P^B$ (charge and discharge), with charging efficiency $\eta_c$.

The analysis rests on the following assumptions. A1) radial single-source topology; A2) the squared-voltage LinDistFlow model with loss terms neglected [22], [23] is adopted as the analytical screening model, and all exactness claims are relative to it; A3) hourly background load profiles are known over $\Omega_{\mathrm{rec}}$; A4) BESS charging at unity power factor, $\Delta Q = 0$; A5) one candidate EVCS–BESS bus is evaluated at a time; A6) no intertemporal network coupling within $\Omega_{\mathrm{rec}}$ (no ramping, tap sequencing, or simultaneous multi-BESS recovery); A7) nonnegative background loads. Let $D(\ell) \subseteq \mathcal{N}^+$ denote the set of buses supplied through branch $l$ and $p_{m,t}^0, q_{m,t}^0 \geq 0$ the background bus loads. Under A2 (lossless aggregation), the background branch flows and squared voltages obey

$$P_{\ell,t}^0 = \sum_{m \in D(\ell)} p_{m,t}^0, \qquad Q_{\ell,t}^0 = \sum_{m \in D(\ell)} q_{m,t}^0, \tag{1}$$

$$v_{m,t}^0 = V_0^2 - 2 \sum_{\ell \in P(m)} \left( r_\ell P_{\ell,t}^0 + x_\ell Q_{\ell,t}^0 \right). \tag{2}$$

## *B. Monitored Sets and the Background-Feasibility Gate*

*Definition 1 (Common-path resistance and influence set)*. For buses $m, i \in \mathcal{N}^+$,

$$R_{\mathrm{com}}(m,i) = \sum_{\ell \in P(m) \cap P(i)} r_\ell \tag{3}$$

and the influence set of bus $i$ is $\mathcal{I}(i) = \{m \in \mathcal{N}^+ : R_{\mathrm{com}}(m,i) > 0\}$, the buses whose voltage is affected by active-power charging at $i$ under the screening model.

*Definition 2 (Monitored set)*. Voltage constraints are enforced over a monitored set $\mathcal{M}_i \subseteq \mathcal{N}^+$. The full monitored set $\mathcal{M}_i = \mathcal{N}^+$ is the primary choice throughout this paper; the candidate-only set $\mathcal{M}_i = \{i\}$ is retained solely as a relaxation/diagnostic (Corollary 1).

*Definition 3 (Background-feasibility gate)*. CSAC at bus $i$ is evaluated only if the background state satisfies, for all $t \in \Omega_{\mathrm{rec}}$: (i) $v_{m,t}^0 \geq V_{\min}^2$ for all $m \in \mathcal{M}_i$; (ii) $\left(P_{\ell,t}^0\right)^2 + \left(Q_{\ell,t}^0\right)^2 \leq (S_\ell^{\max})^2$ for all $\ell \in \mathcal{E}$; and (iii) the source-transformer limit. Otherwise the gate fails and CSAC is undefined.

*Proposition 1 (Gate necessity)*. If any background constraint in Definition 3 is violated at some $t \in \Omega_{\mathrm{rec}}$, then the hour-$t$ feasible charging set is empty for every $p \geq 0$ under A1–A7. Hence, gate failure identifies a network-remediation problem and CSAC is undefined.

*Proof sketch:* Under A7, additional BESS charging cannot relieve a violated background voltage, branch, or transformer constraint in the screening model; thus $p = 0$ is already infeasible.

## *C. Per-Hour Headroom*

Charging $p \geq 0$ at bus $i$ adds $p$ to the active flow of exactly the branches in $P(i)$ (radial, lossless balance under A2), so for any bus $m$,

$$v_{m,t}(p) = v_{m,t}^0 - 2R_{\mathrm{com}}(m,i)p \tag{4}$$

The present formulation retains A5 and evaluates one EVCS–BESS location at a time, so $E_i^{\mathrm{CSAC}}$ is a marginal nodal certificate conditioned on the stated background feeder state. If multiple BESSs recharge simultaneously at a set $\mathcal{C} \subseteq \mathcal{N}^+$ of candidate buses, with $0 \leq p_{i,t} \leq P_i^B$, their charging powers share voltage, branch-thermal, and transformer headrooms; under the same LinDistFlow model,

$$v_{m,t} = v_{m,t}^0 - 2 \sum_{i \in \complement} R_{\mathrm{com}}(m,i) p_{i,t} \tag{5}$$

Hence, sites with different converter ratings compete unequally for the same feeder headroom; individually computed CSAC values are not additive, and simultaneous multi-BESS recovery requires a coupled nodal feasibility region rather than independent scalar certificates.

*Lemma 1 (Exact monitored-set voltage headroom)*. Under A1–A4, $v_{m,t}(p) \geq V_{\min}^2$ for all $m \in \mathcal{N}^+$ if and only if $p \leq \bar{P}_{i,t}^{\mathrm{volt}}$, where

$$\bar{P}_{i,t}^{\mathrm{volt}} = \begin{matrix} \min \\ m \in \mathcal{N}^+ \\ R_{\mathrm{com}}(m,i) > 0 \end{matrix} \left\{ \frac{v_{m,t}^0 - V_{\min}^2}{2R_{\mathrm{com}}(m,i)} \right\} \tag{6}$$

and the bound is attained with equality at the minimizing binding monitor. Hence (6) is exact within the screening model.

*Proof sketch:* substitute the path perturbation into the telescoped recursion (2); linearity in $m$ gives the interval form, and the minimizer attains equality.

The binding monitor is generically a descendant of $i$: for $m$ in the subtree of $i$, $R_{\mathrm{com}}(m,i) = R_{\mathrm{com}}(i,i)$ while $v_{m,t}^0 \leq v_{i,t}^0$, so monitoring only the candidate bus overstates the headroom. After one background pass, (6) is computable in $O(|\mathcal{N}|)$ per candidate by grouping monitors by deepest common ancestor; the direct implementation used here evaluates both feeders in under 10 ms.

*Lemma 2 (Thermal monitoring boundary)*. Under the lossless radial screening model, charging at bus $i$ alters branch active flows only on $P(i)$; restricting the thermal check to $P(i)$,

$$\bar{P}_{i,t}^{\mathrm{th}} = \min_{\ell \in P(i)} \left\{ \sqrt{(S_\ell^{\max})^2 - \left(Q_{\ell,t}^0\right)^2} - P_{\ell,t}^0 \right\} \tag{7}$$

is therefore exact within that model. Under nonlinear AC power flow with constant-power loads this invariance is approximate: the charging-induced voltage depression at the head of an off-path subtree raises the currents drawn by its loads and hence its internal losses, perturbing off-path flows at second order (the product of the subtree loss fraction and the relative squared-voltage change). Accordingly, no AC exactness is claimed, and the AC benchmark of Section IV-F monitors all branches.

The source-transformer headroom, identical across candidates at hour $t$, is $\bar{P}_t^{\mathrm{tr}} = \sqrt{(S_{\mathrm{tr}}^{\max})^2 - \left(Q_{0,t}^0\right)^2} - P_{0,t}^0$, with $P_{0,t}^0$, $Q_{0,t}^0$ the total feeder demand.

## *D. CSAC and Its Properties*

The hour-$t$ screening problem at bus $i$ is the scalar program

$$
\begin{aligned}
& \max_{p} \; p \\
s.t. \quad & 0 \le p \le P^{B} \\
& v_{m,t}(p) \ge V_{\min}^{2}, \qquad \forall m \in \mathcal{M}_i \\
& \left(P_{\ell,t}^{0} + p\right)^{2} + \left(Q_{\ell,t}^{0}\right)^{2} \le (S_{\ell}^{\max})^{2}, \; \forall \ell \in P(i) \\
& \left(P_{0,t}^{0} + p\right)^{2} + \left(Q_{0,t}^{0}\right)^{2} \le (S_{\mathrm{tr}}^{\max})^{2}
\end{aligned}
\tag{8}
$$

whose feasible set, by Lemmas 1–2, is the interval $\left[0, \bar{P}_{i,t}^{\mathrm{abs}}\right]$ with the closed-form solution below. Under a passing gate, all headroom terms are nonnegative; the outer $\max\{0,\cdot\}$ in (9) is retained only as a numerical safeguard. If the gate fails, (9)–(10) are not evaluated and CSAC is undefined.

*Definition 4 (Per-hour absorption and CSAC).*

$$
\bar{P}_{i,t}^{\mathrm{abs}} = \max\left\{0, \; \min\left(\bar{P}_{i,t}^{\mathrm{volt}}, \bar{P}_{i,t}^{\mathrm{th}}, \bar{P}_{t}^{\mathrm{tr}}, P^{B}\right)\right\}, \tag{9}
$$

$$
E_i^{\mathrm{CSAC}} = \sum_{t \in \Omega_{\mathrm{rec}}} \eta_c \, \bar{P}_{i,t}^{\mathrm{abs}} \Delta t. \tag{10}
$$

Theorem 1 (Closed-form maximum recoverable energy). Under A1–A7 and a passing gate, over all charging profiles $\left\{p_{i,t}^{\mathrm{ch}}\right\}_{t \in \Omega_{\mathrm{rec}}}$ with $0 \le p_{i,t}^{\mathrm{ch}} \le P^{B}$ satisfying the monitored voltage, thermal, and transformer constraints at every hour,

$$
\max \sum_{t \in \Omega_{\mathrm{rec}}} \eta_c \, p_{i,t}^{\mathrm{ch}} \Delta t = E_i^{\mathrm{CSAC}} \tag{11}
$$

attained by $p_{i,t}^{\mathrm{ch}} = \bar{P}_{i,t}^{\mathrm{abs}}$.

*Proof sketch:* by Lemma 1 and the affine forms behind (7) and $P_t^{\mathrm{tr}}$, the hour-$t$ feasible set is the interval $\left[0, \bar{P}_{i,t}^{\mathrm{abs}}\right]$; by A6 the joint feasible set is their Cartesian product; the objective is linear and separable with positive weights.

The value of Theorem 1 is the construction of exact per-hour feeder-feasible absorption intervals; the maximization step is deliberately elementary so that the resulting certificate is auditable.

*Corollary 1 (Candidate-only screen is an upper-bound relaxation).* For monitored sets $\mathcal{M}_i \subseteq \mathcal{M}_i'$ whose background-feasibility gates pass, $E_i^{\mathrm{CSAC}}(\mathcal{M}_i') \le E_i^{\mathrm{CSAC}}(\mathcal{M}_i)$. If the tighter gate $\mathcal{M}_i'$ fails $E_i^{\mathrm{CSAC}}(\mathcal{M}_i')$ is undefined by Proposition 1. In particular, when both gates pass, replacing $\mathcal{N}^{+}$ by $\{i\}$ in (6) yields the path-resistance screen $(v_{i,t}^{0} - V_{\min}^{2})/2 \sum_{\ell \in P(i)} r_{\ell}$ and $E_i^{\mathrm{CSAC}}$ (full) $\le E_i^{\mathrm{CSAC}}$ (candidate only).

*Proposition 2 (Recovery-infeasibility certificate).* Suppose $E_{\mathrm{dis}} > E_i^{\mathrm{CSAC}}(\mathcal{M}_i)$ for a gate-admissible monitored set $\mathcal{M}_i$. For any tighter monitored set $\mathcal{M}_i' \supseteq \mathcal{M}_i$ that remains gate-admissible $E_{\mathrm{dis}} > E_i^{\mathrm{CSAC}}(\mathcal{M}_i')$, so no feasible recovery profile restores $E_{\mathrm{dis}}$ within $\Omega_{\mathrm{rec}}$ under the screening model at bus $i$. If the tighter gate fails, Proposition 1 instead yields a network-remediation verdict. Thus, failure certificates transfer to tighter admissible screens; passes do not. The storage overestimation ratio quantifies severity

$$
\mathrm{OR}_i = \frac{E_{\mathrm{dis}} - E_i^{\mathrm{CSAC}}}{E_i^{\mathrm{CSAC}}} \times 100\% \tag{12}
$$

*Proposition 3 (Monotonicity within the admissible domain).* Under A1–A7 and for parameter changes that remain within the background-gate-admissible domain: (i) if background loads scale by $\lambda' \ge \lambda$, then $E_i^{\mathrm{CSAC}}(\lambda') \le E_i^{\mathrm{CSAC}}(\lambda)$; (ii) $E_i^{\mathrm{CSAC}}$ is nondecreasing in $\Omega_{\mathrm{rec}}$ under set inclusion; (iii) $E_i^{\mathrm{CSAC}}$ is nondecreasing in $P^{B}$ and saturates at the value set by the network terms.

*Proof sketch:* (i) under A7, branch flows are nondecreasing and background squared voltages nonincreasing in $\lambda$ by linearity of (2), so every headroom term is nonincreasing; minima preserve monotonicity; under a passing gate, the numerical safeguard in (9) is inactive. (ii) added hours contribute nonnegative terms. (iii) $\min\{\cdot, P^{B}\}$ is nondecreasing and saturates once $P^{B}$ exceeds the network minimum.

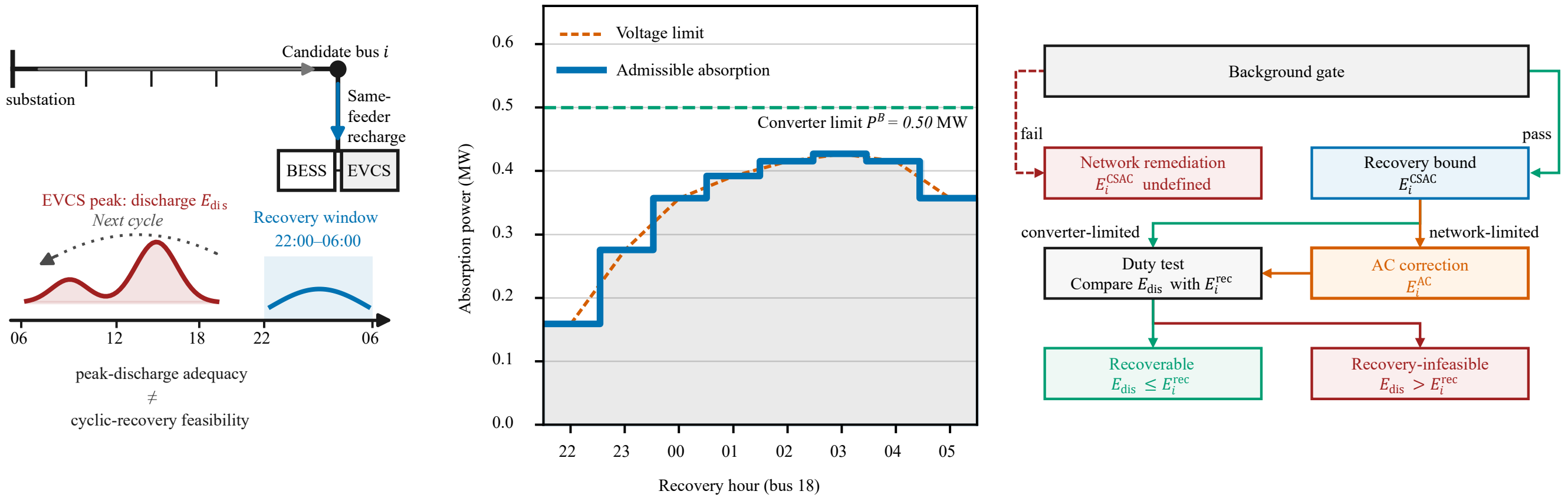

(a) (b) (c)

**Fig. 1.** CSAC concept and recovery-certificate logic. (a) A BESS that supports an EVCS peak must recover the discharged energy through the same feeder before the next cycle, so discharge adequacy does not guarantee cyclic recovery. (b) At Bus 18, monitored-set voltage headroom and the 0.50-MW converter limit define the admissible absorption profile, giving $E_{18}^{\mathrm{CSAC}} = 2.660$ MWh. (c) A failed background gate indicates network remediation; otherwise, the recovery bound is evaluated and, if the AC-correction trigger is activated, $E_i^{\mathrm{AC}}$ replaces $E_i^{\mathrm{CSAC}}$ before comparison with $E_{\mathrm{dis}}$. Here, $E_i^{\mathrm{rec}}$ denotes the recovery-energy bound used for final acceptance, equal to $E_i^{\mathrm{CSAC}}$ when no AC correction is required and to $E_i^{\mathrm{AC}}$ when correction is triggered.

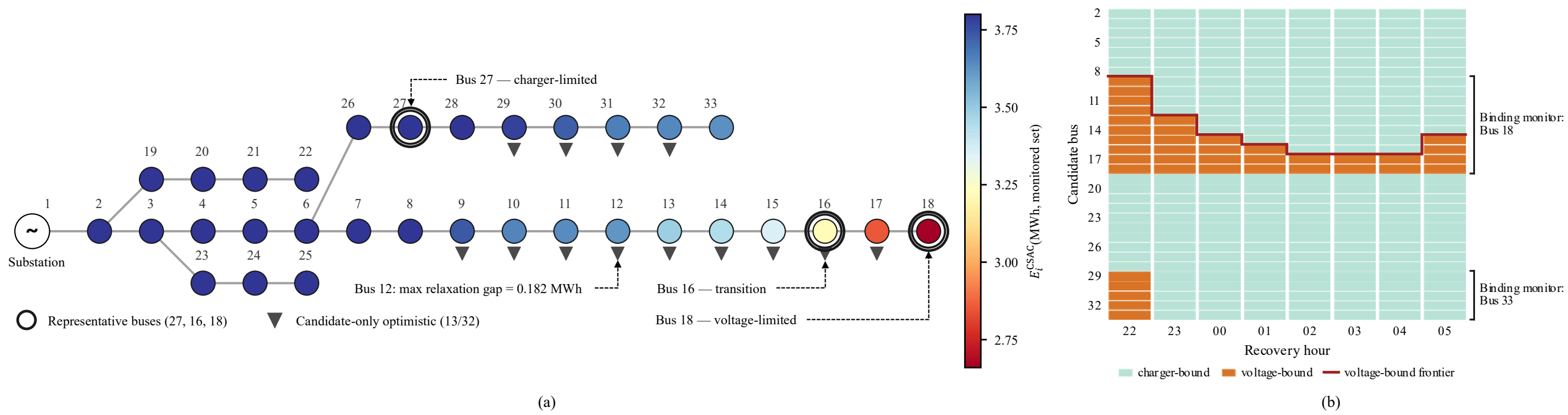

**Fig. 2.** Spatial dependence and binding mechanism of CSAC on the IEEE 33-bus feeder. (a) Full monitored-set $E_i^{\mathrm{CSAC}}$ across candidate buses, with Buses 27, 16, and 18 representing charger-limited, transition, and voltage-limited regimes. Candidate-only monitoring is optimistic at 13 of 32 buses, with the maximum relaxation gap of 0.182 MWh at Bus 12. (b) Bus-hour binding map showing the transition between converter- and voltage-limited recovery. The binding voltage monitor is Bus 18 for the main-feeder region and Bus 33 for the 26–33 lateral, showing why the limiting voltage constraint need not occur at the candidate bus.

### *E. Exactness Boundary and Relation to Hosting Capacity*

Three claims of different strength are made and must not be conflated. First, within the lossless radial LinDistFlow screening model under A1–A7, the monitored-set per-hour absorption intervals are exact (Lemmas 1–2) and $E_i^{\mathrm{CSAC}}$ is the exact maximum recoverable energy (Theorem 1). Second, the candidate-only screen is an upper-bound relaxation (Corollary 1), so its failure certificates transfer while its passes do not (Proposition 2). Third, the LinDistFlow CSAC is an analytical screening quantity that is exact within the stated LinDistFlow assumptions; it is not claimed to be exact under nonlinear AC power flow, and AC validation is applied as an ex-post verification layer (Section IV-F). CSAC can be interpreted as a cyclic recovery hosting capacity, but it is not obtained by integrating a time-series HC study [9].

Coordinated network assets and storage have also been co-planned to enlarge hosting capacity and improve network operation [10]; CSAC instead targets a duty-conditioned nodal recovery-energy bound; the output is an energy quantity compared against a discharged duty through the recovery certificate of Proposition 2; and the analysis is conditioned on a background-feasibility gate whose failure renders the problem undefined rather than zero (Proposition 1). Relative to available transfer capability (ATC) [24], CSAC is nodal, energy-domain, and device-aware; relative to aggregate storage flexibility with energy constraints [12], [25] and to inner approximations of feeder-feasible power sets [26], CSAC resolves bus-level voltage and thermal structure on a radial feeder in closed form and attaches an explicit cyclic-duty certificate. The resulting certificate logic is summarized in Fig. 1.

## III. RECOVERY-CONSTRAINED SIZING FRAMEWORK

Let $E_{\mathrm{dis}}$ denote the BESS energy discharged over one duty cycle, referred to the stored-energy basis with discharge efficiency $\eta_D$ [27]. Three sizing logics are compared. M1 (discharge-side): the energy rating is chosen so the peak-shaving duty is served; the feeder’s recovery capability is not examined. M2 (periodicity-only): M1 plus a terminal/periodic state-of-charge (SoC) constraint in the dispatch model [27]; periodicity is asserted, not certified against the network. M3 (CSAC-constrained): the recoverable duty at bus $i$ is capped by the final recoverable-energy bound $E_i^{\mathrm{rec}}$, which equals $E_i^{\mathrm{CSAC}}$ unless the AC-correction trigger requires the nonlinear value $E_i^{\mathrm{AC}}$. M1 and M2 do not impose the recovery constraint $E_{\mathrm{dis}} \leq E_i^{\mathrm{CSAC}}$; M3 declares $E_{\mathrm{dis}} > E_i^{\mathrm{CSAC}}$ recovery-infeasible by Proposition 2 and reports $\mathrm{OR}_i$.

Two duty classes are used. Controlled duties $E_{\mathrm{dis}} \in \{2.0, 3.2, 5.0\}$ MWh are mechanism-isolation levels bracketing the computed CSAC range. A station-driven duty generates $E_{\mathrm{dis}}$ endogenously: a station with demand profile $P_{\mathrm{EVCS}}(t)$ and grid import cap $P_{\mathrm{cap}}$ discharges the excess,

$$E_{\mathrm{dis}} = \eta_D^{-1} \sum_t \max\{0, P_{\mathrm{EVCS}}(t) - P_{\mathrm{cap}}\}\Delta t \tag{13}$$

with $P_{\mathrm{peak}} = \max_t P_{\mathrm{EVCS}}(t)$ and $P_{\mathrm{cap}} = P_{\mathrm{peak}} - P^B$—the tightest import limit the BESS converter can enforce without exceeding its rating—so that it is not tuned to obtain a desired feasibility verdict.

The workflow is: (1) evaluate the background-feasibility gate; on failure, exit with a network-remediation verdict and do not report a CSAC value. (2) Compute the feeder headrooms from (6)–(7) and $E_i^{\mathrm{CSAC}}$ from (9)–(10). (3) Identify the binding mechanism over the recovery window and evaluate the AC-correction trigger in (14). (4) Set the final recoverable-energy bound $E_i^{\mathrm{rec}}$ to $E_i^{\mathrm{CSAC}}$ if no correction is required, or to $E_i^{\mathrm{AC}}$ otherwise. (5) Issue the final cyclic-recovery verdict from $E_{\mathrm{dis}} \leq E_i^{\mathrm{rec}}$, while $\mathrm{OR}_i$ in (12) is retained as the screen-based severity metric:

$$\text{AC correction required} \leftrightarrow E_i^{\mathrm{CSAC}} < \eta_c P^B |\Omega_{\mathrm{rec}}| \Delta t \tag{14}$$

## IV. NUMERICAL STUDIES AND VALIDATION

### *A. Systems, Settings, and Reproducibility*

The IEEE 33-bus feeder uses the Baran–Wu data [28]. All non-root buses are treated as candidate EVCS–BESS locations; no end-of-feeder siting assumption is imposed. Because the original IEEE 33-bus benchmark does not specify conductor ampacities, $S_\ell^{\max}$ is interpreted here as an adopted branch apparent-power planning limit rather than a conductor-derived physical thermal rating; the exact limits used in the study are documented in the reproducibility package. The IEEE 69-bus feeder uses the standard branched topology and is validated by reproducing the canonical base case (minimum voltage 0.90919 p.u. at bus 65 and 225.0 kW losses at rated load with $V_0$ = 1.00 p.u.) [22], [29], [30]. The AC layer uses a forward–backward sweep (FBS) solver [31] with explicit checks for non-finite voltage iterates; any NaN or Inf value is treated as nonconvergence. Screening accuracy is reported as

$$\delta_E = \frac{E_{\text{screen}} - E_{\text{AC}}}{E_{\text{screen}}} \times 100\% \tag{15}$$

All results use the full monitored set as primary; candidate-only values appear only in columns explicitly labeled as the relaxation. The system and study settings are summarized in Table I.

TABLE I
SYSTEMS AND STUDY SETTINGS

| Item | IEEE 33-bus | IEEE 69-bus |
| --- | --- | --- |
| Buses/branches | 33 / 32 | 69 / 68 |
| $S_{\text{base}}, V_{\text{base}}$ | 10 MVA, 12.66 kV | 10 MVA, 12.66 kV |
| $V_0$ (study / stress) | 1.02 / 1.00 p.u. | 1.02 p.u. |
| Transformer | 20 MVA | 30 MVA |
| $V_{\min}$ | 0.95 p.u. | |
| $\Omega_{\text{rec}}$ | 22:00−06:00 (8h; 6/10 h in sensitivity) | |
| $P^B; \eta_c = \eta_D$ | 0.50 MW (0.25/1.00 in sens.); 0.95 | |
| Voltage monitoring | Full monitored set (candidate only: relaxation) | |
| 69-bus validation | 0.9092 p.u. at bus 65; 225.0kW ($V_0$ = 1.00, rated) | |

Note: Accuracy metric: $\delta_E = (E_{\text{screen}} - E_{\text{AC}}) / E_{\text{screen}} \times 100\%$.

### *B. IEEE 33-Bus Baseline and the Monitored-Set Effect*

The gate passes at all 32 candidate buses. CSAC spans the charger ceiling $\eta_c P^B |\Omega_{\text{rec}}| \Delta t$ = 3.800 MWh down to 2.660 MWh at bus 18—a 30.0% spread with median 3.800 MWh—so identical storage hardware has location-dependent recoverable energy before any duty is considered. The BESS converter binds in 85.2% of bus-hours (hereafter, charger-limited) and voltage in 14.8%; thermal and transformer limits never bind at this loading as shown in Fig. 2(a).

The monitored set is material, not cosmetic. The candidate-only relaxation exceeds the monitored-set value at 13 of 32 buses, with the maximum excess of 0.182 MWh occurring at bus 12. At the representative transition bus 16, the candidate-only and monitored-set values are 3.334 and 3.216 MWh, respectively, giving a 0.118-MWh relaxation gap. In every voltage-bound hour, the limiting voltage monitor is a descendant bus: bus 18 for the main-feeder region and bus 33 for the 26–33 lateral, consistent with Lemma 1. This descendant-monitor structure and the migrating voltage-bound frontier are shown in Fig. 2(b).

### *C. Sensitivity to Window, Load, and Charger Rating*

Table II and Fig. 3 report the sensitivity study. Within the admissible domain, the trends follow Proposition 3, while gate failure is handled by Proposition 1. The monotonicity is nonuniform across buses because two different mechanisms carry it: the window and charger move the ceiling, which every charger-limited bus tracks exactly, whereas load severity erodes the voltage floor, which only buses with binding monitors feel. The window and charger act on the ceiling (2.850 / 3.800 / 4.750 MWh for 6/8/10 h; 1.900 / 3.800 / 7.600 MWh for $P^B$ = 0.25 / 0.50 /1.00 MW), while load severity acts on every voltage term: the spread collapses to 2.4% at 70% load and widens to 54.1% at 115%. The share of buses at which the monitored set departs from the candidate-only relaxation widens with stress in the same way—13/32 at nominal load, 21/32 at 115%, 19/32 at $P^B$ = 1.00 MW. Two regime shifts deserve emphasis: at $\lambda$ = 1.15 and at $P^B$ = 1.00 MW, the exemplar “charger-limited” bus 27 leaves the ceiling (3.486 and 7.416 MWh, respectively) under the monitored set, while the candidate-only screen would still report it at the ceiling—a qualitative difference, not a rounding one. At $V_0$ = 1.00 p.u. the gate fails (background voltage violations in 5.5% of bus-hours); consistent with Proposition 1, CSAC is undefined and no truncated values are reported.

### *D. IEEE 69-Bus: Validation and Gate Stress*

At nominal loading the IEEE 69-bus feeder passes the full monitored-set gate at all 68 candidate buses (minimum background window voltage 0.9595 p.u. LinDistFlow, 0.9578 p.u. AC), and the monitored-set CSAC reproduces the 33-bus structure: 59 of 68 buses at the 3.800 MWh ceiling, with voltage-limited values down to 3.393 MWh confined to the heavily loaded lateral (buses 57–65). Because the premise of this paper is demand growth driven by transport electrification, the gate is then stressed by uniform background scaling. At $\lambda$ = 1.2, the candidate-only gate excludes buses 61–

TABLE II
CSAC SENSITIVITY UNDER THE FULL MONITORED SET (IEEE 33-BUS)

| Scenario | $E_{\max}$ | $E_{\min}$ | Median | Spread | Voltage-bound bus-hours | Gate | $n_{\neq}$ | max $\Delta E$ (MWh) | Bus 27 | Bus 16 | Bus 18 |
| --- | --- | --- | --- | --- | --- | --- | --- | --- | --- | --- | --- |
| Window 6 h | 2.850 | 1.925 | 2.850 | 32.4% | 16.7% | PASS | 13/32 | 0.182 | 2.850 | 2.326 | 1.925 |
| Window 8 h | 3.800 | 2.660 | 3.800 | 30.0% | 14.8% | PASS | 13/32 | 0.182 | 3.800 | 3.216 | 2.660 |
| Window 10 h | 4.750 | 3.006 | 4.714 | 37.0% | 20.0% | PASS | 15/32 | 0.459 | 4.750 | 3.640 | 3.006 |
| Load 70% | 3.800 | 3.708 | 3.800 | 2.4% | 1.2% | PASS | 1/32 | 0.004 | 3.800 | 3.800 | 3.708 |
| Load 100% | 3.800 | 2.660 | 3.800 | 30.0% | 14.8% | PASS | 13/32 | 0.182 | 3.800 | 3.216 | 2.660 |
| Load 115% | 3.800 | 1.920 | 3.475 | 54.1% | 28.5% | PASS | 21/32 | 0.496 | 3.486 | 2.349 | 1.920 |
| $P^B$ = 0.25 MW | 1.900 | 1.813 | 1.900 | 4.6% | 2.3% | PASS | 5/32 | 0.036 | 1.900 | 1.847 | 1.813 |
| $P^B$ = 0.50 MW | 3.800 | 2.660 | 3.800 | 30.0% | 14.8% | PASS | 13/32 | 0.182 | 3.800 | 3.216 | 2.660 |
| $P^B$ = 1.00 MW | 7.600 | 2.660 | 7.154 | 69.1% | 46.9% | PASS | 19/32 | 1.517 | 7.416 | 3.254 | 2.660 |
| $V_0$ = 1.00 p.u. | gate FAIL (5.5% of bus-hours violate voltage) | | | | | FAIL | 31/32 | – | undefined (Prop. 1: remediation) | | |

Note: Spread $= (E_{\max} - E_{\min})/\text{Median} \times 100\%$; $n_{\neq}$ is the number of candidates for which candidate-only and full-set CSAC differ; $\Delta E = E_i^{\text{cand}} - E_i^{\text{full}}$. At $V_0$ = 1.00 p.u., the full monitored-set gate fails; therefore, $n_{\neq}$ and $\Delta E$ are undefined.

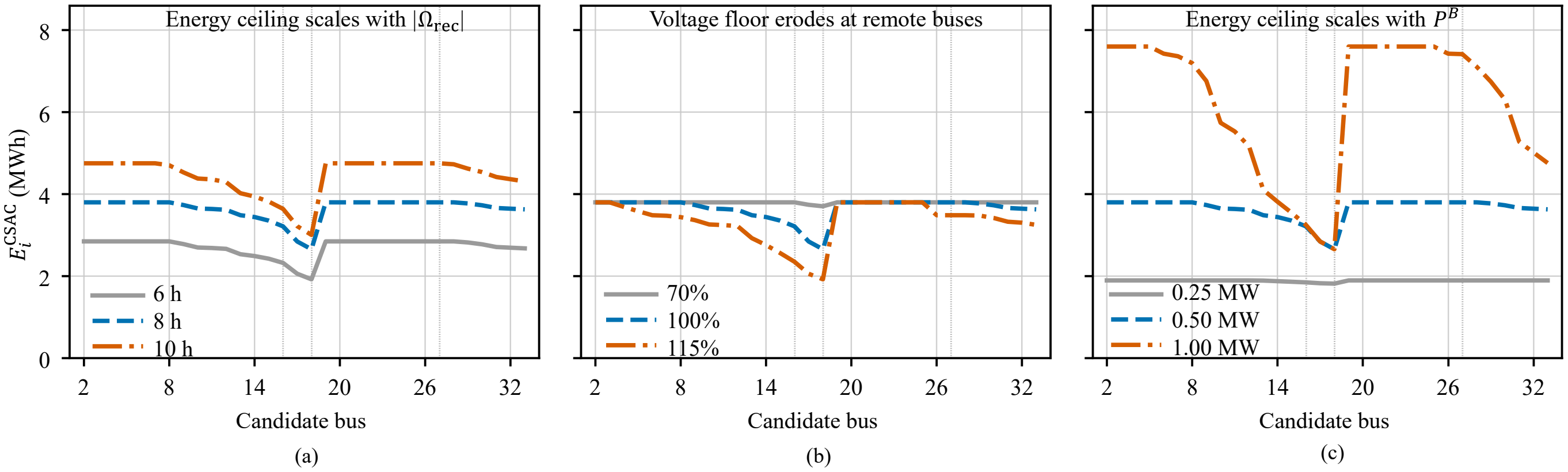

**Fig. 3.** CSAC sensitivity on the IEEE 33-bus feeder. (a) Longer recovery windows increase the energy ceiling. (b) Higher background loading erodes voltage headroom at remote buses. (c) Larger converter ratings increase recoverable energy only until feeder constraints become binding. The three panels illustrate the monotonic mechanisms established in Proposition 3.

65 and the full monitored-set gate fails; by Proposition 1 the monitored-set CSAC becomes undefined feeder-wide, and the case converts from a storage-sizing problem into a network-remediation problem. At $\lambda = 1.4$, the exclusion extends to buses 59–65. Candidate-screen values on the surviving buses (min 3.457 and 3.420 MWh at $\lambda = 1.2$ and 1.4) are diagnostics of the relaxed screen only and are not certificates—this is precisely the truncation hazard the gate exists to remove. Fig. 4 localizes the transition: the background violations are confined to the heavily loaded lateral, yet under the full monitored-set gate of Definition 3 they render CSAC undefined feeder-wide by Proposition 1. The localization of the background-voltage violations and the associated PASS-to-FAIL transition are shown in Fig. 4.

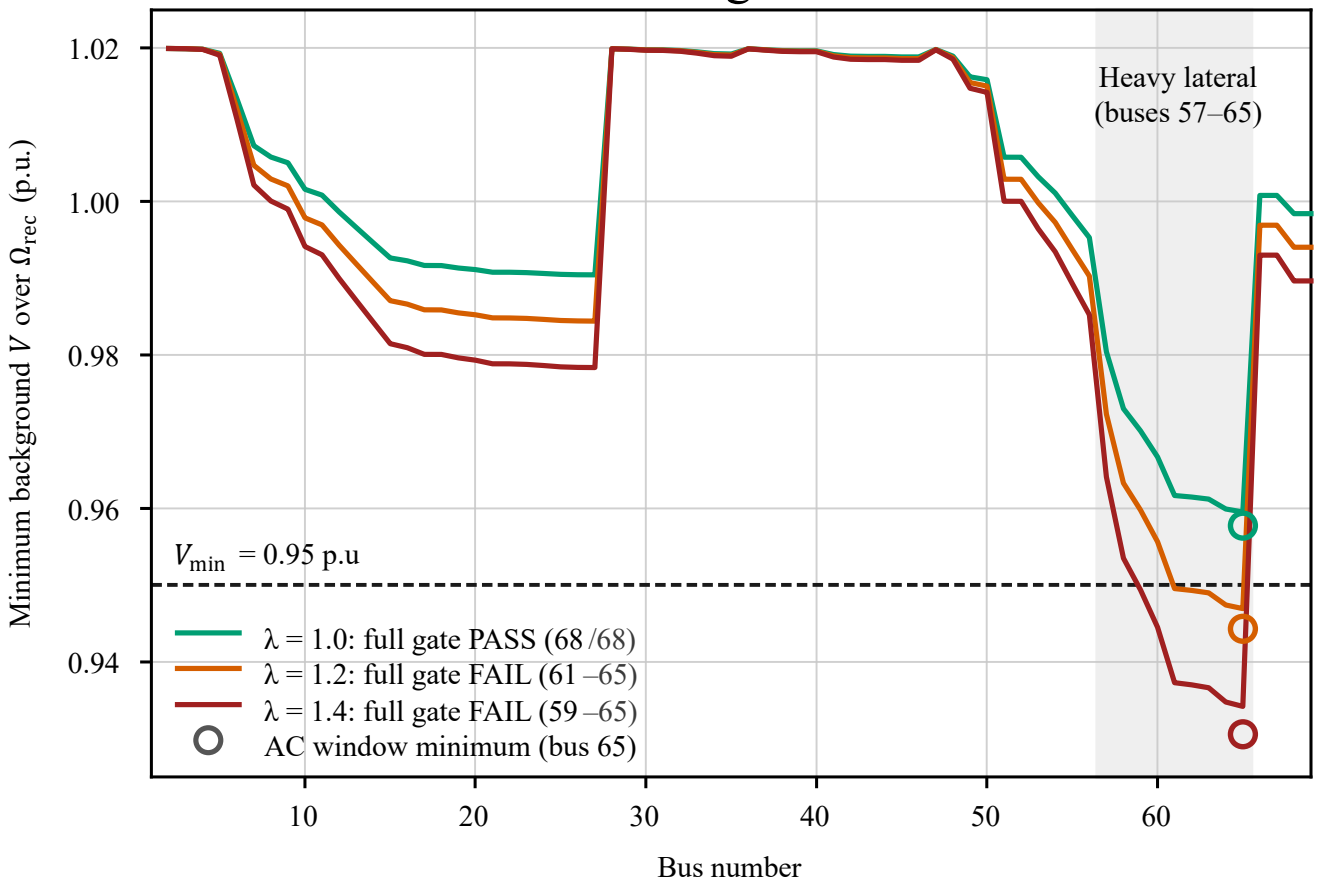

**Fig. 4.** Background-feasibility stress on the IEEE 69-bus feeder. Minimum background voltage over $\Omega_{rec}$ is shown for $\lambda$ = 1.0, 1.2, and 1.4. The full monitored-set gate passes at $\lambda = 1.0$; background violations occur at buses 61–65 and 59–65 for $\lambda$ = 1.2 and 1.4, respectively, causing feeder-wide gate failure and a transition from storage sizing to network remediation.

### *E. Recovery-Aware Sizing and the EVCS-Driven Duty*

The station-driven duty uses a 6 × 150 kW station (0.90 MW installed) following a deterministic two-peak utilization profile with a morning shoulder peaking at 08:00 and a dominant evening peak at 18:00 ($P_{peak}$ = 0.855 MW; 8.10 MWh/day), consistent with the U.S. National Household Travel Survey (NHTS)-derived arrival-time distribution of extreme-fast-charging stations in [32], which exhibits a morning peak at 07:00–09:00 and an evening peak at 17:00–20:00. An independent fast-charging usage study predicts a pronounced evening concentration, with 45% of daily fast charges occurring between 15:00 and 19:00 [33]. Measured commercial-site data further confirm substantial temporal variation in fast-charging demand [34], while a real-world dataset from 244 fast-charging stations demonstrates irregular aggregated charging-power patterns [35]. Fast-charging sessions are short relative to the one-hour duty discretization, with measured commercial-site charging averaging about 19 min [34]. The hourly station-power profile is therefore constructed from the adopted arrival pattern; the full utilization vector is provided in the released code. The cap is derived as $P_{cap} = P_{peak} - P^B$ = 0.355 MW, so the BESS converter can enforce the import limit without exceeding its rating; it is not tuned to obtain a desired feasibility verdict. Equation (13) with $\eta_D$ = 0.95 over the duty period 06:00–21:00 (disjoint from $\Omega_{rec}$) yields $E_{dis}$ = 2.821 MWh, with the peak BESS discharge exactly 0.500 MW. (At a looser reference cap of 0.40 MW the duty falls to 2.158 MWh and is recoverable at all three representative buses.)

Three results carry the section. First, the station-driven duty is recoverable at buses 27 and 16 but certified recovery-infeasible at the voltage-limited bus 18 (OR = +6.1%): an ordinarily specified fast-charging station lands inside the band where the certificate discriminates by location. Second, the controlled 3.2 MWh duty exhibits all three workflow outcomes across the buses: at bus 27 it passes the screen with margin and is confirmed by the AC benchmark; at bus 18 it fails the monitored-set screen, which certifies recovery infeasibility within the analytical screening model; the AC benchmark confirms the same verdict; and at bus 16 it passes the monitored-set screen by 0.5% while failing the AC-corrected check (3.216 vs. 3.004 MWh). The bus-16 case is reported precisely because it is marginal: voltage enters the binding set there, the trigger (14) fires, and the AC-corrected value—not the screen value—governs acceptance. Third, at the 5.0 MWh duty, discharge-side sizing (M1/M2) overestimates the recoverable duty by 31.6–88.0% depending on location. In contrast, M1 and M2 would accept all tested duties whenever the installed battery satisfies the discharge-side requirement because neither formulation evaluates feeder-side recovery capability. The resulting location- and duty-dependent verdicts are summarized in Fig. 5.

## *F. Full-Feeder AC Benchmark and Correction Policy*

The screen is benchmarked against per-hour full-feeder AC bisection: for every candidate bus and recovery hour, the charging power is bisected to the largest value for which the FBS solution satisfies the 0.95 p.u. minimum voltage over all buses and the ratings of all branches and the transformer (tolerance 0.5 kW). The resulting maximum AC-feasible charging powers are integrated over $\Omega_{\mathrm{rec}}$ with charging efficiency $\eta_c$ to obtain $E_i^{\mathrm{AC}}$, the nonlinear recovery-energy bound used whenever the AC-correction trigger is activated. Under the stated single-bus and time-decoupled assumptions, the nonlinear recovery problem is separable by hour. Ramping, tap sequencing, or simultaneous multi-BESS recovery would remove this separability and require a coupled AC optimal power flow formulation.

Across the 32 candidate buses, the closed-form screen requires zero nonlinear AC solves, whereas the benchmark requires 1,002 FBS solves (both complete in well under a second on this feeder—the operative quantity is the solve count, which scales multiplicatively with candidates, hours, and planning scenarios: the ten-scenario study of Table II re-screens in closed form instantly but would require on the order of $10^4$ AC solves). Accuracy exhibits a sharp two-regime structure. At the 17 buses where the charger binds in all hours, $|\delta_E| \leq 0.26\%$: the screen may be adopted directly. At the 15 buses where voltage binds in at least one hour, the screen is optimistic by 1.25–7.78% under the full monitored set (mean 1.44%, max 7.78% at bus 17), against a mean of 2.50% and a maximum of 9.90% (bus 16) for the candidate-only relaxation. The monitored set is thus not only exact within the model but materially closer to AC: at bus 16 the 9.90% relaxation gap decomposes into 3.30 percentage points of monitored-set relaxation and 6.60 points of LinDistFlow linearization, while at the leaf bus 18 the entire 7.65% gap is linearization. These results support the binary policy (14): charger-limited screening values are adopted directly; voltage-limited values are reduced to the AC-corrected figure before final recovery assessment. Marginal charger-limited cases may still be AC-replayed when strict nonlinear feasibility is required. All AC-corrected trajectories satisfy the voltage limit by construction, with maximum branch loading below 38%. The two-regime fidelity structure and the decomposition of candidate-only relaxation from LinDistFlow linearization error are shown in Fig. 6.

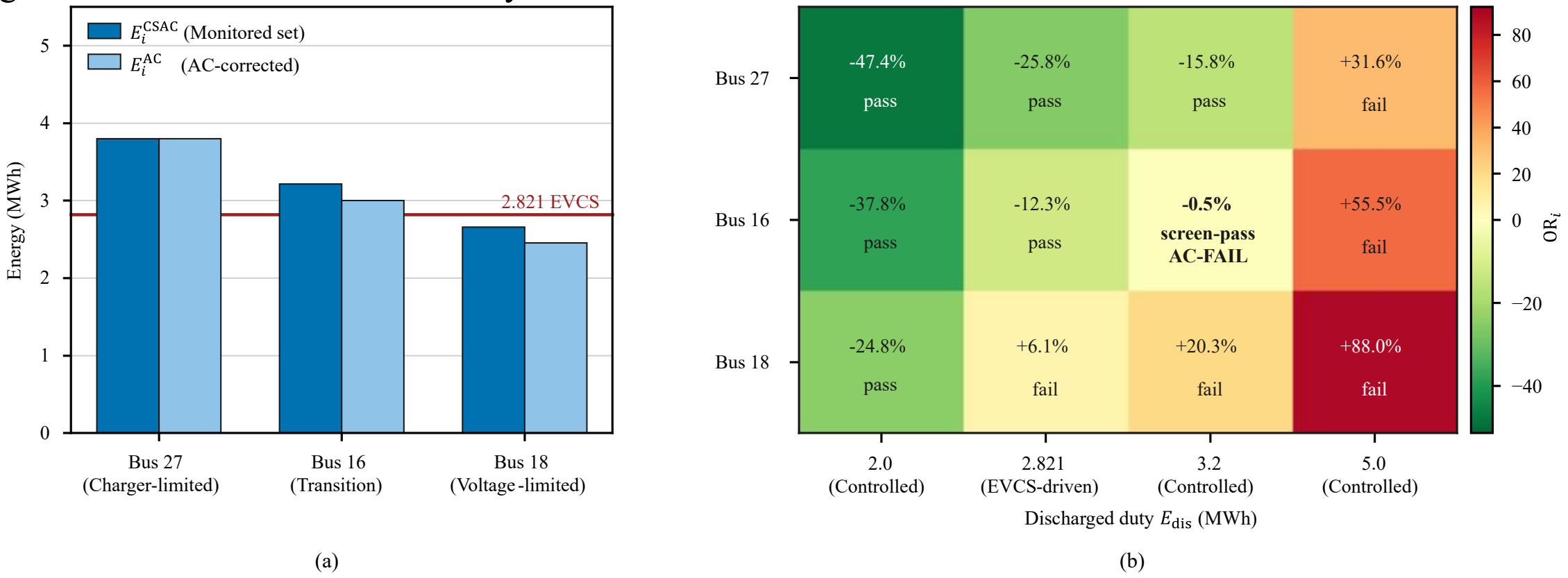

**Fig. 5.** Recovery-aware sizing at representative buses. (a) Full monitored-set $E_i^{\mathrm{CSAC}}$ and AC-corrected $E_i^{\mathrm{AC}}$ compared with the EVCS-driven duty $E_{\mathrm{dis}} = 2.821$ MWh at buses 27, 16, and 18. (b) Signed overestimation ratio $\mathrm{OR}_i$ and screen/AC-corrected feasibility verdicts across discharged duties. The bus-16, 3.2 MWh case is screen-feasible but AC-infeasible, illustrating the need for AC correction in voltage-limited cases.

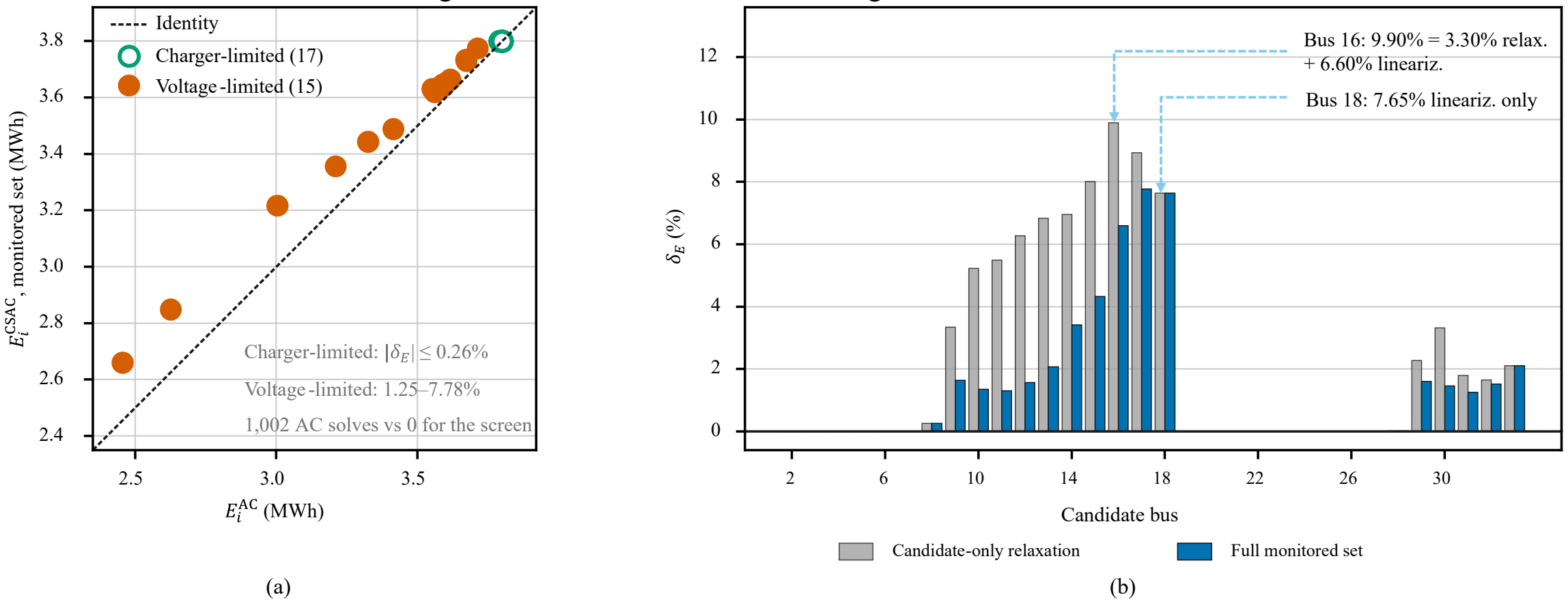

**Fig. 6.** Fidelity boundary of the analytical CSAC screen. (a) Monitored-set $E_i^{\mathrm{CSAC}}$ versus nonlinear $E_i^{\mathrm{AC}}$ for the 32 candidate buses. Charger-limited cases remain within 0.26% of the AC benchmark, while voltage-limited cases exhibit 1.25–7.78% optimism and therefore trigger AC correction. (b) Per-bus screening-gap decomposition showing that full monitored-set screening removes the candidate-only relaxation component, leaving the residual linearization error.

## V. Discussion and Conclusion

For distribution planning, CSAC changes the order in which the EVCS–BESS problem is assessed. Rather than sizing the battery from the discharge requirement and subsequently testing whether the resulting schedule can be sustained, the feeder is first screened for its ability to restore the discharged energy. A failed background-feasibility gate therefore denotes a network-remediation problem rather than a zero-CSAC site, as illustrated by the IEEE 69-bus feeder, where a 20% increase in background loading changes the planning domain from storage sizing to feeder remediation. Accordingly, CSAC is not an investment optimizer, but it provides a pre-investment classification. A failed background gate identifies cases in which additional BESS energy capacity cannot remedy the pre-existing feeder violation under the stated recovery model, so network remediation must precede storage sizing. When the gate passes, the feeder is admissible for recovery assessment and the subsequent comparison $E_{\mathrm{dis}} \leq E_i^{\mathrm{rec}}$ determines whether the proposed BESS duty is cyclically supportable before detailed sizing or economic optimization. Within the admissible domain, the certificate also explains why increasing battery energy capacity alone cannot resolve recovery infeasibility: $E_i^{\mathrm{CSAC}}$ is determined by feeder state, electrical location, recovery duration and converter capability rather than by the installed battery energy rating. The AC benchmark further identifies a useful fidelity boundary. Charger-limited cases remain within 0.26% of the nonlinear reference, whereas voltage-limited cases exhibit 1.25–7.78% optimism, providing a physically interpretable trigger for when the closed-form screen can be used directly and when an AC-corrected value should govern acceptance.

The baseline formulation assumes unity-power-factor BESS charging to preserve the scalar closed-form recovery certificate. With joint $P$-$Q$ control, reactive support may increase voltage headroom, but active and reactive power share the inverter capability $p_{i,t}^2 + q_{i,t}^2 \leq \left(S_i^{\mathrm{inv}}\right)^2$, where $S_i^{\mathrm{inv}}$ is the inverter apparent-power rating. Hence, a $P$-$Q$-enabled CSAC extension requires a two-dimensional inverter-feasibility region rather than a scalar correction to the present active-power certificate. Likewise, constant charge and discharge efficiencies are used here to preserve an auditable feeder-side certificate. Practical battery health imposes an additional device-side charging limit that depends on operating power, C-rate, SoC, and temperature. Such constraints should be layered on top of, rather than embedded into, CSAC: a battery-aware usable-recovery calculation may replace the constant converter ceiling $P^B$ in (9) by a state-dependent safe charging limit $P_{i,t}^{\mathrm{safe}}(\mathrm{SoC}, T, \mathrm{C-rate}) \leq P^B$. Such state-dependent limits generally introduce intertemporal coupling and therefore form a downstream battery-aware layer beyond Theorem 1. Accordingly, $E_i^{\mathrm{CSAC}}$ remains the maximum network-deliverable recovery energy, whereas the battery-aware bound represents the portion that is usable without violating battery-health constraints.

The network models impose a second scope boundary. The IEEE 33-bus and IEEE 69-bus systems provide controlled, balanced radial benchmarks that are appropriate for isolating the spatial and constraint-driven mechanisms underlying CSAC, but they do not represent all features of practical distribution feeders. Phase unbalance may cause one phase to reach its voltage or thermal limit well before the positive-sequence equivalent indicates a violation. Distributed photovoltaic (PV) generation can enter through the background net injection while the resulting state remains within A7; reverse-flow or overvoltage regimes require extending the gate and headroom model. Within the present domain, $p_{m,t}^0 = p_{m,t}^L - p_{m,t}^{\mathrm{PV}}$, which modifies the voltage, thermal, and transformer headrooms from which $E_i^{\mathrm{CSAC}}$ is constructed. PV can increase recovery capability when local generation reduces net feeder demand during $\Omega_{\mathrm{rec}}$, whereas high penetration may instead introduce reverse-flow or overvoltage constraints and shift the binding mechanism. The resulting economic choice among grid-only operation, local PV, BESS deployment, combined PV–BESS operation, and feeder reinforcement is downstream of the physical CSAC certificate and requires investment, degradation, and operating-cost models beyond the present scope. The balanced no-PV studies used here are therefore mechanism-isolation benchmarks rather than a complete representation of field operation.

Overall, the results establish CSAC as a feeder-side pre-optimization certificate for cyclic BESS feasibility at EV fast-charging stations. On the IEEE 33-bus feeder, identical 0.5-MW hardware yields $E_i^{\mathrm{CSAC}}$ values from 3.800 to 2.660 MWh solely because of electrical location; the 2.821-MWh EVCS-driven duty is recoverable at the charger-limited and transition buses but not at the voltage-limited bus, and discharge-side sizing overestimates recoverable duty by up to 88.0% in the tested cases. Full monitored-set screening removes candidate-only optimism of up to 0.182 MWh, while the nonlinear benchmark requires 1,002 AC solves against zero for the analytical screen. These results support the use of CSAC as a computationally light screening layer before detailed BESS scheduling, interconnection assessment or investment optimization. Extensions to $P$-$Q$ capable converters, degradation-aware recovery, unbalanced three-phase feeders, distributed PV and simultaneous multi-BESS operation would broaden the certificate from the present feeder-side screening model toward field-scale planning applications.